\documentclass[11pt,a4paper]{article}
\usepackage[textwidth=146mm,textheight=238mm,centering]{geometry}

\usepackage[english]{babel}
\usepackage{tikz}
\usepackage{amsmath,amssymb,amsthm}
\usepackage[unicode,hidelinks]{hyperref}
\hypersetup{pdftitle={The Minimum Size of a Euclidean Tree Cover},pdfauthor={Boris Chervonenkis, Andrey Kupavskii},pdflang={en-US}}

\DeclareMathOperator{\diam}{diam}
\newtheorem{thm}{Theorem}
\newtheorem{lemma}{Lemma}
\theoremstyle{remark}
\newtheorem*{remark}{Remark}
\theoremstyle{plain}
\newtheorem{cor}{Corollary}
\newcommand{\R}{\mathbb R}
\newcommand{\N}{\mathbb N}
\newcommand{\bibdoi}[1]{\href{https://doi.org/#1}{doi:\nolinkurl{#1}}}
\newcommand{\cl}[1]{\overline{#1}}
\newcommand{\eps}{\varepsilon}
\begin{document}
\begin{center}
{\LARGE\bfseries The Minimum Size of a Euclidean Tree Cover\par}

\vspace{.8em}
{\large Boris~Chervonenkis\qquad Andrey~Kupavskii\par}
\vspace{.35em}
{\small Laboratory of Combinatorial and Geometric Structures\\
Moscow Institute of Physics and Technology, Dolgoprudny, Russia\par}
\end{center}

\begin{abstract}
A tree cover of a finite metric space is a family of trees on its point set. The length of each edge is the distance between its endpoints. A cover has stretch at most~$C$ if, for every pair of points, the distance between them in at least one of the trees is at most~$C$ times their original distance.

We prove that for every positive integer $d$, the minimum number of trees needed to cover all nonempty finite subsets of $\R^d$ with a stretch bound depending only on $d$ is~$d$.

The lower bound extends to any finite-dimensional compact metric space~$X$. If there exist $k\in\N$ and $C\ge1$ such that every nonempty finite subset of $X$ admits a cover by $k$ trees of stretch at most~$C$, then the Lebesgue covering dimension of $X$ is at most~$k$.

For the upper bound, we construct $d$ trees on each nonempty finite set $X\subset\R^d$. For every nonempty $Y\subseteq X$, the diameter of $Y$ in at least one of these trees is at most $C(d)$ times its Euclidean diameter.
\end{abstract}

\section{Introduction}\label{sec:intro}

Let $(F,\rho)$ be a nonempty finite metric space. For a tree $T$ with vertex set $F$, assign length $\rho(x,y)$ to each edge $xy$. Write $d_T(x,y)$ for the length of the unique simple path from $x$ to $y$ in~$T$. A family of trees $T_1,\ldots,T_k$ on $F$ is a \emph{tree cover of stretch at most $C$} if, for all $x,y\in F$,
\begin{equation}\label{cover}
  \rho(x,y)\le\min_{1\le i\le k}d_{T_i}(x,y)\le C\rho(x,y).
\end{equation}
The first inequality follows from the triangle inequality. The index of a tree attaining the minimum may depend on the pair~$(x,y)$.

For a positive integer $d$, let $k(d)$ be the least positive integer $k$ for which there exists a constant $C=C(d)$ such that every nonempty finite set $F\subset\R^d$ with the Euclidean metric admits a cover by $k$ trees of stretch at most~$C$.

On the line, it suffices to join consecutive points in increasing order of their coordinates, so $k(1)=1$. In the plane, every spanning tree on the vertices of a regular $n$-gon has stretch at least $cn$ for some absolute constant $c>0$~\cite[Section~4]{bkt}. The equality $k(2)=2$ was proved independently by Bikeev, Kupavskii, and Turevskii~\cite{bkt} and by Le, Milenkovi\'c, Solomon, and Zhang~\cite{lmsz}. Chen, Tan, and Xu~\cite{ctx} proved that two trees do not suffice to cover toroidal grids with constant stretch. Since these grids embed into $\R^3$ with constant distortion, it follows that $k(3)\ge3$ (see~\cite[Section~1]{lptt}).

The shifted grid method of Chan~\cite{chan} yields $k(d)\le d+1$ with a suitable choice of grids~\cite{bkt,conde}. The following theorem confirms a conjecture of Bikeev, Kupavskii, and Turevskii~\cite[Section~5.1]{bkt}.

\begin{thm}\label{th:main}
For every positive integer $d$, we have $k(d)=d$.
\end{thm}

\subsection{Related work}

For fixed $d$ and $\eps\to0$, a theorem of Arya et al.~\cite{arya} gives an upper bound of $O_d(\eps^{-d}\log(1/\eps))$ on the number of trees needed to cover a finite subset of $\R^d$ with stretch at most $1+\eps$. This bound was improved to $O_d(\eps^{1-d}\log(1/\eps))$ in~\cite{chang}.

For a fixed number of trees, one may ask for the smallest achievable stretch. For general finite metrics, lower bounds on the stretch were obtained in~\cite{chtx,ctx} using methods from combinatorial topology.

The bound of $d+1$ trees extends to diameters of arbitrary subsets. By Conde's theorem~\cite[Theorem~A]{conde}, there are $d+1$ dyadic grids such that every finite set $Y\subset\R^d$ of positive diameter lies in a cube $Q$ of one of the grids with $\diam Q\le c_d\diam Y$. In each grid, join the first input point in each occupied cube (in a fixed order) to the first in its parent whenever they differ, and complete the resulting forest to a tree. Summing a geometric series shows that the diameter of $Y$ in the tree for the chosen grid is at most four times that of~$Q$.

Bikeev, Kupavskii, and Turevskii~\cite[Section~5.1]{bkt} introduced strong tree covers of the integer grid, in which one tree must work for all pairs between two given unit neighborhoods. They proved that at least $(d+1)/2$ trees are necessary and that two suffice in the plane. We derive the exact bound of $d$ trees in Section~\ref{sec:grid}.

\subsection{The dimension and diameter bounds}\label{sec:bounds}

We prove the lower bound for finite-dimensional compact metric spaces. We write $\dim$ for the Lebesgue covering dimension.

\begin{samepage}
\begin{thm}\label{th:low}
Let $(X,\rho)$ be a finite-dimensional compact metric space and let $S$ be a dense subset of~$X$. Suppose that there exist $k\in\N$ and $C\ge1$ such that every nonempty finite set $F\subseteq S$ admits a cover by $k$ trees of stretch at most~$C$. Then $\dim X\le k$.
\end{thm}
\end{samepage}

Theorem~\ref{th:low} remains valid for trees with positive edge lengths and additional vertices, called \emph{Steiner vertices}, provided that~\eqref{cover} holds on~$F$. Indeed, by Gupta's theorem~\cite{gupta}, removing the Steiner vertices and resetting the edge lengths to the distances in $F$ gives a cover by $k$ trees of stretch at most $8C$ (see Section~\ref{sec:removal}). The same bound holds for every nonempty subset of $F$ by treating all vertices outside the subset as Steiner vertices.

We prove the upper bound for the diameters of arbitrary subsets. Write $\|x\|_\infty=\max_{1\le i\le d}|x_i|$. For every $x\in\R^d$, we have $\|x\|_\infty\le\|x\|_2\le\sqrt d\,\|x\|_\infty$.

Let $T$ be a tree on a finite set $X\subset\R^d$. For each nonempty $Y\subseteq X$, put
\[
  \diam_\infty Y=\max_{x,y\in Y}\|x-y\|_\infty,\qquad
  \diam_T Y=\max_{x,y\in Y}d_T(x,y).
\]

\begin{samepage}
\begin{thm}\label{th:up}
For every positive integer $d$, there is a constant $C(d)$ with the following property. On every nonempty finite set $X\subset\R^d$, one can construct $d$ trees $T_0,\ldots,T_{d-1}$ with Euclidean edge lengths such that for every nonempty $Y\subseteq X$,
\begin{equation}\label{up:diam}
 \min_{0\le j<d}\diam_{T_j}Y\le C(d)\diam_\infty Y.
\end{equation}
\end{thm}
\end{samepage}

\begin{proof}[Proof of Theorem~\ref{th:main}]
Apply Theorem~\ref{th:low} with $S=X=[0,1]^d$. Since $\dim[0,1]^d=d$~\cite[Corollary~1.8.4]{eng}, we obtain $k(d)\ge d$. Taking $Y=\{x,y\}$ in~\eqref{up:diam} and using $\|x-y\|_\infty\le\|x-y\|_2$ gives $k(d)\le d$.
\end{proof}

\subsection{Proof overview}

In Section~\ref{sec:low}, we choose a countable dense set $S$. A diagonal argument applied to covers of its finite subsets yields a coloring $\chi$ of pairs of points in~$S$. By induction on the number of colors, we prove that for all $L,R\subseteq S$,
\[
             \dim(\cl L\cap\cl R)\le|\chi(L\times R)|.
\]
Put $n=\dim(\cl L\cap\cl R)$ and $m=|\chi(L\times R)|$. In the induction step, when $n\ge2$, we choose a color and two points of~$S$. We define a closed set $Z$ by cutting the trees of the chosen color at the midpoints of the paths between the two points. For every such choice, we can locally reduce the number of colors and use induction to obtain $\dim Z\le m-1$. We then choose the color and the two points so that Alexandroff's theorem on Cantor manifolds yields $\dim Z\ge n-1$. Thus $n\le m$. Taking $L=R=S$ gives Theorem~\ref{th:low}.

In Section~\ref{sec:up}, we construct nested grids by successively dividing coordinate intervals into thirds. We assign a word to each grid edge and use it to determine which of the $d$ trees contains the edge. By tracking how the words change as we coarsen the grid, we find, for each $Y$, a tree in which all points of $Y$ are joined to a common vertex by paths of length at most $C'(d)\diam_\infty Y$. Finally, we remove the Steiner vertices using Gupta's theorem~\cite{gupta}.

\section{Lower bound}\label{sec:low}

For a compact metric space $X$, the condition $\dim X\le n$ means that for every $\eps>0$ there is a finite open cover of $X$ by sets of diameter less than $\eps$ such that each point belongs to at most $n+1$ members of the cover. We set $\dim\varnothing=-1$. We will use the monotonicity of dimension for closed subspaces and the countable sum theorem for closed sets~\cite[Theorems~1.5.3 and~1.7.7]{eng}. If $X=\bigcup_{i=1}^{\infty}F_i$ and each $F_i$ is closed in~$X$, then
\[
                        \dim X=\sup_{i\ge1}\dim F_i.
\]

A compact metric space $Y$ of dimension $n\ge1$ is called an \emph{$n$-dimensional Cantor manifold} if $\dim(F_0\cap F_1)\ge n-1$ for any two proper closed subsets $F_0,F_1$ of $Y$ with $F_0\cup F_1=Y$. By Alexandroff's theorem on Cantor manifolds~\cite[Theorems~1.7.7 and~1.9.9]{eng}, every compact metric space of dimension $n\ge1$, $n<\infty$, contains an $n$-dimensional Cantor manifold.

\begin{lemma}\label{lem:cantor}
Let $Y$ be an $n$-dimensional Cantor manifold, $n\ge1$. Suppose that $Y=F_0\cup F_1$, where $F_0,F_1$ are closed in $Y$ and each has nonempty interior in~$Y$. Then
\[
                         \dim(F_0\cap F_1)\ge n-1.
\]
\end{lemma}

\begin{proof}
The space $Y$ has no isolated points. Indeed, if $y$ were an isolated point, then $\{y\}$ and $Y\setminus\{y\}$ would be two disjoint proper closed sets covering $Y$, contrary to the definition of a Cantor manifold.

We can therefore choose two distinct points, one in the interior of $F_0$ and the other in the interior of $F_1$. Choose disjoint open neighborhoods $V_0\subseteq F_0$ and $V_1\subseteq F_1$ of these points in~$Y$. The sets
\[
                F'_0=F_0\setminus V_1,\qquad F'_1=F_1\setminus V_0
\]
are proper closed subsets of~$Y$. They cover $Y$ since $V_0\subseteq F'_0$ and $V_1\subseteq F'_1$. Hence
\[
           n-1\le\dim(F'_0\cap F'_1)\le\dim(F_0\cap F_1).
\qedhere
\]
\end{proof}

\subsection{Coloring pairs and induction on the number of colors}

\begin{proof}[Proof of Theorem~\ref{th:low}]
If $X$ is finite, then $\dim X\le0$. Suppose that $X$ is infinite. Since the compact metric space $X$ is separable, $S$ contains a countable subset dense in~$X$. Replacing $S$ by such a subset, write $S=\{s_1,s_2,\ldots\}$. All closures below are taken in~$X$.

For each $N\ge1$, let $S_N=\{s_1,\ldots,s_N\}$. By hypothesis, $S_N$ admits a cover by $k$ trees $T_1^{(N)},\ldots,T_k^{(N)}$ with the same stretch bound $C$ for all~$N$. Denote the metric of the $i$th tree by $d_i^{(N)}$. For $x,y\in S_N$, put
\[
       \chi_N(x,y)=\min\{i:d_i^{(N)}(x,y)\le C\rho(x,y)\}.
\]
By~\eqref{cover}, the color $\chi_N(x,y)$ is defined for every pair in $S_N\times S_N$, including pairs of the form $(x,x)$.

Enumerate the pairs in $S\times S$ as $q_1,q_2,\ldots$ and put $I_0=\mathbb N$. For each $j\ge1$, choose an infinite set $I_j\subseteq I_{j-1}$ such that $\chi_N(q_j)$ is defined and constant for $N\in I_j$. This is possible because both entries of $q_j$ belong to $S_N$ for all sufficiently large $N$ and there are only finitely many colors. Choose $N_j\in I_j$ successively so that $N_1<N_2<\ldots$. For each $\ell$, the value of $\chi_{N_j}(q_\ell)$ is the same for all $j\ge\ell$. Denote this value by $\chi(q_\ell)$.

Fix any finite collection of pairs in $S\times S$. For all sufficiently large $N$ in the sequence $(N_j)$, we have, simultaneously for all pairs $(x,y)$ in this collection,
\begin{equation}\label{stable}
             d_{\chi(x,y)}^{(N)}(x,y)\le C\rho(x,y).
\end{equation}

For any $L,R\subseteq S$, put $K=\cl L\cap\cl R$. We claim that
\begin{equation}\label{ind}
                 \dim K\le|\chi(L\times R)|,
\end{equation}
where $\chi(L\times R)$ is the set of colors of pairs $(x,y)$ with $x\in L$ and $y\in R$. Taking $L=R=S$ will give $\dim X\le k$ by the density of~$S$.

We proceed by induction on $m=|\chi(L\times R)|$. If $m=0$, then $L=\varnothing$ or $R=\varnothing$, so $K=\varnothing$. Let $m\ge1$ and suppose that~\eqref{ind} holds for every pair of subsets of $S$ whose Cartesian product uses fewer than $m$ colors.

Put $n=\dim K$. We must show that $n\le m$. For $n\le1$ this follows from $m\ge1$. Henceforth assume that $n\ge2$.

Choose an arbitrary color $c\in\chi(L\times R)$ and call it red. Choose any two distinct points $b_0,b_1\in S$.

For each sufficiently large $N$ in $(N_j)$, let $p_N$ be the midpoint of the path from $b_0$ to $b_1$ in the metric of $T_c^{(N)}$. If $p_N$ lies in the interior of an edge, subdivide the edge at $p_N$, preserving path lengths. Assign sign $0$ to the vertices of the component of $T_c^{(N)}\setminus\{p_N\}$ containing $b_0$ and sign $1$ to all other vertices, including $p_N$. Write $\sigma_N(x)$ for the sign of $x\in S_N$. Then $\sigma_N(b_0)=0$ and $\sigma_N(b_1)=1$. The sign is constant on each component of $T_c^{(N)}\setminus\{p_N\}$, so the path between any two vertices of different signs passes through $p_N$.

We apply the diagonal argument used for the colors of pairs to the signs of $s_1,s_2,\ldots$. This gives a subsequence $(N_{j_\ell})_{\ell\ge1}$ along which, for each $x\in S$, the sign $\sigma_N(x)$ is eventually constant. Denote its eventual value by $\sigma(x)$. Inequality~\eqref{stable} continues to hold along this subsequence.

For $j=0,1$, put
\[
 L_j=\{x\in L:\sigma(x)=j\},\qquad R_j=\{y\in R:\sigma(y)=j\}.
\]
Consider the closed set
\begin{equation}\label{Z}
               Z=\cl{L_0}\cap\cl{L_1}\cap\cl R.
\end{equation}
We first prove that $\dim Z\le m-1$ for every choice of $c,b_0,b_1$ and every subsequence along which the signs stabilize. We then choose $c,b_0,b_1$ so that $\dim Z\ge n-1$. Together these bounds give $n\le m$.

\subsection{An upper bound on the dimension of \texorpdfstring{$Z$}{Z}}

Let $(x,y)$ and $(x',y')$ be two red pairs in $S\times S$ with $\sigma(x)\ne\sigma(y)$ and $\sigma(x')\ne\sigma(y')$. Choose a single index $N$ from the last subsequence so that all four points belong to $S_N$, their signs agree with their limiting signs, and~\eqref{stable} holds for both pairs. In the tree $T=T_c^{(N)}$, both paths pass through the same point $p_N$. Hence
\begin{equation}\label{paths}
\begin{aligned}
 \rho(x,x')&\le d_T(x,x')\le d_T(x,p_N)+d_T(p_N,x')\\
 &\le d_T(x,y)+d_T(x',y')\le C\bigl(\rho(x,y)+\rho(x',y')\bigr).
\end{aligned}
\end{equation}

Call a point $z\in X$ exceptional if every neighborhood of $z$ contains a red pair whose endpoints have different signs. Let $z,z'$ be two exceptional points. For each $\eps>0$, choose two such pairs $(x,y)$ and $(x',y')$ in the open balls $B(z,\eps)$ and $B(z',\eps)$, respectively. By~\eqref{paths} and the triangle inequality,
\[
 \rho(z,z')\le\rho(z,x)+\rho(x,x')+\rho(x',z')<(4C+2)\eps.
\]
Thus $z=z'$, so the set $E\subseteq X$ of exceptional points contains at most one point.

Let $U$ be any open subset of $X$ containing no red pair whose endpoints have different signs. Put
\[
\begin{aligned}
 P_U&=\cl{L_0\cap U}\cap\cl{R_1\cap U},\\
 Q_U&=\cl{L_1\cap U}\cap\cl{R_0\cap U}.
\end{aligned}
\]
\goodbreak
On each of the products
\[
 (L_0\cap U)\times(R_1\cap U),\qquad (L_1\cap U)\times(R_0\cap U)
\]
the only colors that occur belong to $\chi(L\times R)\setminus\{c\}$. This set has cardinality $m-1$ since $c\in\chi(L\times R)$. By the induction hypothesis,
\begin{equation}\label{dims}
                     \dim P_U\le m-1,\qquad \dim Q_U\le m-1.
\end{equation}

We claim that $Z\cap U\subseteq P_U\cup Q_U$. For $z\in Z\cap U$, it follows from~\eqref{Z} that
\[
 z\in\cl{L_0}\cap\cl{L_1},\qquad z\in\cl R=\cl{R_0}\cup\cl{R_1}.
\]
If $z\in\cl{R_1}$, then $z\in\cl{L_0}\cap\cl{R_1}$. Since $U$ is open and contains $z$, the intersection of any neighborhood of $z$ with $U$ is again a neighborhood of $z$. It meets both $L_0$ and $R_1$. Thus $z\in P_U$. If $z\in\cl{R_0}$, the same argument with $L_1$ and $R_0$ gives $z\in Q_U$.

Let $\mathcal U$ be the family of all open balls with centers in $S$ and positive rational radii that contain no red pair with endpoints of different signs. The family $\mathcal U$ is countable and covers $X\setminus E$. Indeed, for each $z\in X\setminus E$ there exists $t>0$ such that $B(z,t)$ contains no such pair. Choose $s\in S$ with $\rho(s,z)<t/2$ and a rational number $q$ such that
\[
                  \rho(s,z)<q<t-\rho(s,z).
\]
Then $z\in B(s,q)\subseteq B(z,t)$, so $B(s,q)\in\mathcal U$.

Consequently,
\[
           Z\subseteq E\cup\bigcup_{U\in\mathcal U}(P_U\cup Q_U).
\]
All the sets on the right are closed in~$X$. Intersecting them with $Z$ gives a countable closed cover of~$Z$. By~\eqref{dims} and the inequality $\dim E\le0\le m-1$, each member of this cover has dimension at most $m-1$. The countable sum theorem gives
\begin{equation}\label{upper}
                           \dim Z\le m-1.
\end{equation}

\subsection{A lower bound on the dimension of \texorpdfstring{$Z$}{Z}}

Put
\[
            A=\cl{L_0}\cap\cl R,\qquad B=\cl{L_1}\cap\cl R.
\]
Since $\cl L=\cl{L_0}\cup\cl{L_1}$, we have
\begin{equation}\label{AB}
                      A\cup B=K,\qquad A\cap B=Z.
\end{equation}

By Alexandroff's theorem, the compact metric space $K$ of dimension $n\ge2$ contains an $n$-dimensional Cantor manifold~$Y$.

The choice of $K$ and $Y$ is independent of $c,b_0,b_1$. Whenever we change $c,b_0,b_1$, we define the signs and the sets $L_0,L_1,A,B,Z$ anew. The bound~\eqref{upper} and the identities~\eqref{AB} hold for every such choice.

By~\eqref{AB}, the sets $A\cap Y$ and $B\cap Y$ are closed in $Y$, cover $Y$, and intersect in $Z\cap Y$. By Lemma~\ref{lem:cantor}, to obtain $\dim Z\ge n-1$ it suffices to choose $c,b_0,b_1$ so that both $A\cap Y$ and $B\cap Y$ have nonempty interior in~$Y$.

Since $\dim Y=n\ge2$, the set $Y$ is infinite. Choose $m+1$ distinct points in $Y$ and let $\delta$ be the minimum distance between any two of them. Fix $0<r<\delta/(4C+2)$ and consider the open balls in $X$ of radius $r$ centered at the chosen points.

In each of these balls $U$, choose a point $b(U)\in R\cap U$. Such a point exists because the center of the ball lies in $Y\subseteq\cl R$. For each $i\in\chi(L\times R)$, put
\[
                  G_i(U)=\{x\in L\cap U:\chi(x,b(U))=i\}.
\]
Since $Y\subseteq\cl L$, the set $U$ is open, and there are only finitely many colors, we have
\[
                  Y\cap U\subseteq\cl{L\cap U}
                     =\bigcup_{i\in\chi(L\times R)}\cl{G_i(U)}.
\]
The sets $Y\cap U\cap\cl{G_i(U)}$ are closed in $Y\cap U$ and cover it. At least one of them has nonempty interior in $Y\cap U$, since a finite intersection of dense open sets is dense. As $Y\cap U$ is open in $Y$, this set also has nonempty interior in~$Y$.

Assign one such color $i$ to each ball. By the pigeonhole principle, two balls $U_0,U_1$ receive the same color. Call their common color $c$ red and set $b_j=b(U_j)$ for $j=0,1$. Then $\rho(b_0,b_1)\ge\delta-2r>4Cr$.

For this choice of $c,b_0,b_1$, make the cut described above and pass to a subsequence along which the signs stabilize. Fix $j\in\{0,1\}$ and $x\in G_c(U_j)$. For each sufficiently large $N$ in this subsequence, write $T=T_c^{(N)}$. By~\eqref{stable},
\[
 d_T(x,b_j)\le C\rho(x,b_j)<2Cr
   <\tfrac12\rho(b_0,b_1)\le\tfrac12 d_T(b_0,b_1)=d_T(b_j,p_N).
\]
Thus the path from $x$ to $b_j$ avoids $p_N$. The points $x$ and $b_j$ lie in the same component of $T\setminus\{p_N\}$, so $\sigma(x)=j$. Hence $G_c(U_j)\subseteq L_j$.

By the choice of color for each ball, there is a nonempty open subset $V_j$ of $Y$ such that $V_j\subseteq Y\cap U_j\cap\cl{G_c(U_j)}$. The inclusion just proved and the relation $Y\subseteq\cl R$ give
\[
          V_j\subseteq Y\cap\cl{G_c(U_j)}
             \subseteq Y\cap\cl{L_j}\cap\cl R,\qquad j=0,1.
\]
Thus $V_0\subseteq A\cap Y$ and $V_1\subseteq B\cap Y$. By Lemma~\ref{lem:cantor} and~\eqref{upper},
\[
              n-1\le\dim(Z\cap Y)\le\dim Z\le m-1,
\]
so $n\le m$. This proves~\eqref{ind}.

Since $S$ is dense, taking $L=R=S$ in~\eqref{ind} gives $\dim X\le|\chi(S\times S)|\le k$.
\end{proof}

\section{Upper bound}\label{sec:up}

We now prove Theorem~\ref{th:up}. Put $\rho(x,y)=\|x-y\|_\infty$. For $d=1$, it suffices to join consecutive points of $X$ in increasing order of their coordinates. In this case $C(1)=1$. The assertion is immediate when $X$ is a singleton. We henceforth assume that $d\ge2$ and $|X|\ge2$.

By successively refining a grid, we construct $d$ trees $\widehat T_0,\ldots,\widehat T_{d-1}$ with Steiner vertices. Each grid edge is assigned to one of these trees. We then proceed from finer to coarser cells, defining walks in each tree starting at the points of $X$. For each $Y\subseteq X$ with $|Y|\ge2$, we find a tree in which the walks from all points of $Y$ lead to a common vertex. We bound their lengths in terms of $\diam_\infty Y$ and remove the Steiner vertices.

\subsection{Construction of the trees}\label{sec:construction}

A \emph{cell} is a product of $d$ closed intervals of positive length. Start with the cube $[0,1]^d$. At each step, choose a coordinate axis and divide every cell into three equal parts by hyperplanes perpendicular to that axis. Cycle through the axes in the order $1,\ldots,d$. We call one pass through all $d$ axes a \emph{round}. After $h$ rounds, the grid consists of cubes of side length $3^{-h}$.

Set $N=(d+3)^{d+1}$. In Section~\ref{sec:common}, once the side length of the cubes exceeds $\diam_\infty Y$, we will perform a further $N$ rounds of coarsening. Choose a scaling and a translation so that
\[
 X\subset (1/3,2/3)^d,\qquad \diam_\infty X<3^{-N-2}.
\]
We also require that no coordinate of any point of $X$ be of the form $p/3^q$, where $p,q$ are integers and $q\ge0$. In each coordinate, only countably many shifts are excluded. The inverse transformation multiplies both sides of~\eqref{up:diam} by the same factor.

Stop the refinement after $H$ rounds, where $H$ is chosen so that
\[
 3^{-H}<\min_{x,y\in X,\ x\ne y}\rho(x,y).
\]
At each step, every point $x\in X$ lies in the interior of a unique cell. We call the projection of this cell onto axis $i$ the \emph{coordinate interval} of $x$ along that axis.

We call the endpoints of the grid intervals on each axis \emph{marks}. Label the marks $0$ and $1$ with the letters $A$ and $B$, respectively. When dividing an interval, retain the labels of its endpoints and label the two new marks so that the letters alternate. Thus $AB$ becomes $ABAB$ and $BA$ becomes $BABA$. We refer to the endpoints of an interval labeled $A$ and $B$ as its $A$-endpoint and $B$-endpoint, respectively.

Assign to each edge of a cell a word of length $d$ over the alphabet $\{A,B,*\}$. If the edge is parallel to axis $j$, place a star in position $j$. In each other position, write the letter labeling the corresponding fixed coordinate of the edge. Each word with exactly one star specifies a unique edge of the cell. An edge shared by several cells is counted only once. Assign the edge to $\widehat T_a$, where $a$ is the number of occurrences of $A$ in its word. All $d$ values of $a$ from $0$ to $d-1$ occur in every cell.

We construct the trees as abstract graphs. To each vertex of a tree we assign a point of $\R^d$. Distinct vertices may have the same coordinates. We identify vertices only as specified below. The length of each edge is the Euclidean distance between its endpoints.

For each $a$, start with disjoint copies of all edges of the initial cube that belong to $\widehat T_a$. Subdivide each edge at its midpoint and join one of the midpoints to all the others. In the resulting tree, each selected grid edge is represented by a path of the same length. Subsequent subdivisions of this path preserve its length. From now on, a grid edge in a tree will refer to the entire path representing it.

\begin{figure}[htbp]
\centering
\begin{tikzpicture}[x=1cm,y=1cm,every node/.style={font=\small},
  old/.style={line width=1.05pt}, add/.style={line width=1.15pt,dash pattern=on 3pt off 1.5pt}]
\draw[thin] (0,0) rectangle (4.5,1.9);
\draw[thin] (3,0)--(3,1.9);
\draw[old] (0,1.9)--(4.5,1.9) node[pos=.83,above] {$f$};
\draw[add] (1.5,1.9)--(1.5,0) node[midway,right] {$e$};
\fill (1.5,1.9) circle (2pt) node[above] {$P$};
\foreach \x/\lab in {0/A,1.5/B,3/A,4.5/B}
   \node[below] at (\x,0) {$\lab$};
\node[left] at (0,0) {$A$}; \node[left] at (0,1.9) {$B$};
\node at (2.25,-.85) {Grid};
\begin{scope}[xshift=6.4cm]
\draw[old] (0,1.9)--(4.5,1.9) node[pos=.80,above] {$f=(*,B)$};
\foreach \x in {0,1.5,2.25,3,4.5} \fill (\x,1.9) circle (1.6pt);
\draw[add] (1.5,1.9)--(1.5,0) node[midway,right] {$e=(B,*)$};
\fill (1.5,1.9) circle (2pt) node[above] {$P$};
\draw[fill=white] (1.5,0) circle (2pt) node[right=3pt] {new vertex};
\node at (2.25,-.85) {Part of the tree};
\end{scope}
\end{tikzpicture}
\caption{Refinement along the horizontal axis for $d=2$. Both coordinates of the upper endpoint of the new edge $e$ are labeled $B$. The edge $e$ is attached to $f$ at this endpoint.}
\label{fig:join}
\end{figure}
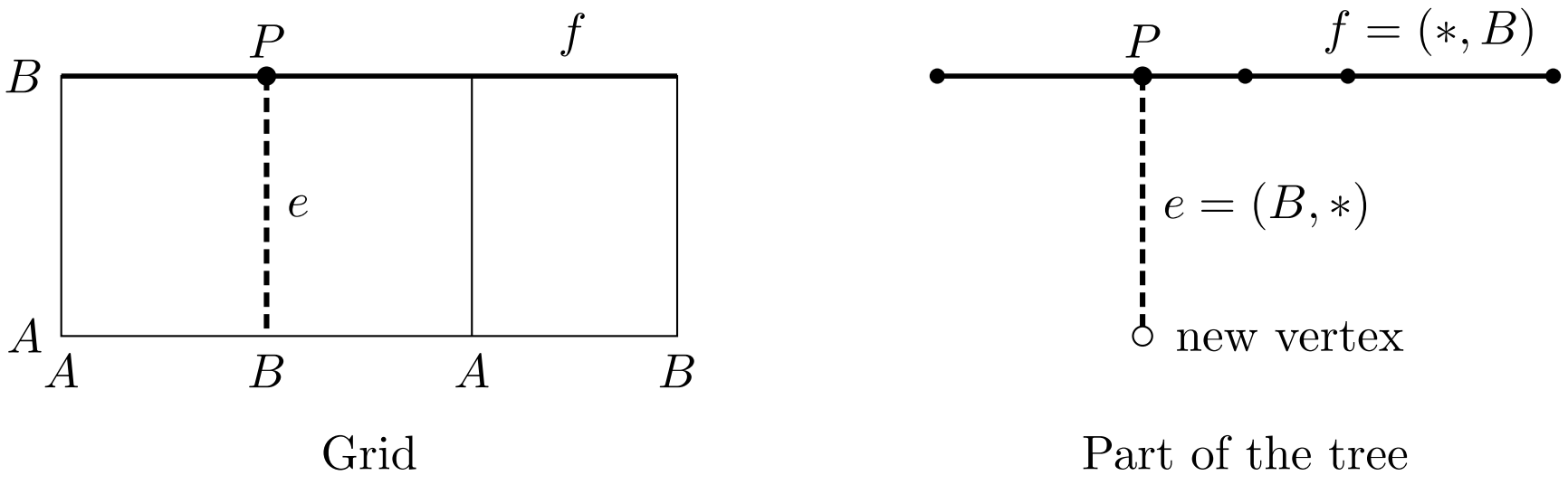

Consider a refinement along axis $i$. Divide each grid edge in direction $i$ into three equal parts by subdividing the corresponding path in the tree at the two new marks. Assign all three parts to the same tree. Let $e$ be a new edge in a direction $j\ne i$. Its $i$th coordinate is a new mark. Let $D$ be its label. Choose the endpoint $P$ of $e$ whose $j$th coordinate is also labeled $D$. The point $P$ lies in the interior of a unique edge $f$ of the previous grid in direction $i$. Identify the chosen endpoint of $e$ with the vertex obtained by subdividing $f$ at $P$. Make the other endpoint of $e$ a new vertex (Figure~\ref{fig:join}).

In positions $i,j$, the words for $e$ and $f$ have $(D,*)$ and $(*,D)$, respectively. They agree in all other positions. Thus moving from $e$ to $f$ exchanges the star and the letter $D$. The two words therefore contain the same number of occurrences of $A$, so $e$ and $f$ belong to the same tree. Each operation either subdivides an edge or adds a leaf, so the graphs remain trees at every step.

After the last round, for each point $x\in X$ and each $a$, choose any edge of $\widehat T_a$ among the edges of the cube containing $x$. Attach $x$ as a leaf to the midpoint of this edge, subdividing the edge if necessary.

Interchanging $A$ and $B$ preserves the attachment rule and changes the index of the tree $\widehat T_a$ from $a$ to $d-1-a$.

\subsection{Choosing a tree from a common vertex}\label{sec:vertex}

Let $P=(P_1,\ldots,P_d)$ be a grid vertex in $(0,1)^d$. Consider the step at which $P$ first became a grid vertex. Exactly one of its coordinates was introduced as a new mark at this step, since each step refines the grid along a single axis. Write $D(P)$ for the label of this mark.

\begin{lemma}\label{lem:vertex}
Consider all grid edges incident to $P$ in directions $j$ for which $P_j$ is labeled $D(P)$. These edges belong to a single tree and share a common vertex in that tree corresponding to~$P$.
\end{lemma}

\begin{proof}
Suppose the grid was refined along axis $i$ when $P$ first appeared. The two parts of the old edge in direction $i$ that meet at $P$ share the vertex created by the subdivision. By the attachment rule, every edge incident to $P$ in a direction $j\ne i$ for which $P_j$ is labeled $D(P)$ is attached at this same vertex. Under subsequent refinements, each of these edges retains a portion incident to $P$. This portion still has the same endpoint in the tree.
\end{proof}

Suppose that at some step the cells containing the points of a set $Y\subseteq X$ have a common vertex $P\in(0,1)^d$. By symmetry between the two letters, we may assume that $D(P)=B$. Let $I$ be the set of indices $i$ for which $P_i$ is labeled $A$, and put $a=|I|$. Since at least one coordinate is labeled~$B$, we have $a<d$.

In each of these cells, consider an edge whose word has the letter $A$ in precisely the positions in~$I$. The remaining positions contain copies of $B$ and a single star. All fixed coordinates of the edge agree with the corresponding coordinates of $P$, and the coordinate of $P$ in the position of the star is labeled $B$. Thus the edge has $P$ as an endpoint and satisfies the condition of Lemma~\ref{lem:vertex}.

It therefore suffices to construct, in $\widehat T_a$, a walk from each point $x\in Y$ to an edge of its cell with the prescribed arrangement of the letters $A$. All these walks can then be extended along the respective edges to a common vertex of the tree.

\subsection{Walks and word updates}\label{sec:words}

Fix the trees just constructed and consider the grids in reverse order. We call one pass through the axes $d,d-1,\ldots,1$ a \emph{reverse round}.

For each point $x\in X$ and each tree $\widehat T_a$, mark the grid edge whose midpoint is adjacent to $x$ in the tree. Begin the walk by moving from $x$ to this midpoint. At each step, we mark one edge of the cell containing $x$ so that the walk ends on the path representing this edge in the tree.

When we coarsen the cell along axis $i$, the marked edge may remain unchanged or become part of a longer edge in direction $i$. In either case, mark the corresponding edge of the coarser cell and stay at the current vertex. In all other cases, the marked edge $e$ was introduced by the refinement that this step reverses. Follow $e$ to its point of attachment to $f$ and mark $f$. All fixed coordinates of $f$ are endpoints of the coordinate intervals of $x$ in the coarser cell. Thus $f$ is an edge of this cell.

Hence, if position $i$ of the word for the marked edge contains a letter and the corresponding mark disappears when the grid is coarsened, that letter and the star exchange places. In all other cases the word remains unchanged.

For the walks in $\widehat T_a$ to reach the edges described in Section~\ref{sec:vertex}, it suffices that the copies of $A$ occupy the prescribed positions $I$ simultaneously for all $x\in Y$. The next lemma gives conditions on the coordinate intervals that ensure this, regardless of the initial words.

\begin{lemma}\label{lem:words}
Let $x\in X$, $I\subseteq\{1,\ldots,d\}$, and $a=|I|<d$. Partition a sequence of consecutive reverse rounds into $d+1$ nonempty consecutive blocks $J_0,\ldots,J_d$. Suppose that on each axis in $I$, the $A$-endpoint of the coordinate interval of $x$ remains fixed throughout the sequence, and that on each axis outside $I$, the $A$-endpoint changes at least once in each of the blocks $J_1,\ldots,J_d$. Then, at the end of the sequence, the letter $A$ occupies precisely the positions in $I$ in the word for the marked edge in $\widehat T_a$.
\end{lemma}

\begin{proof}
We distinguish the $a$ copies of the letter $A$ as they move. Once a copy of $A$ occupies a position in $I$, it stays there for the rest of the sequence. Suppose that at the end some position $i\in I$ contains a different symbol. Then each time we process axis $i$, this position contains either the star or $B$. When an interval is coarsened and its $A$-endpoint is retained, the opposite $B$-endpoint disappears. Thus immediately after each step along axis $i$, the star is in position~$i$.

Starting at $i$, we process the positions in the order
\[
                 i,\ i-1,\ \ldots,\ i-(d-1)\pmod d.
\]
Here we represent residue classes by the integers from $1$ to~$d$. Immediately after a step along axis $i$, the star is in the first position in this order. Until the next step along axis $i$ or the end of the sequence, each successive position lies to the right of all positions already visited on this pass. At each exchange, the star moves to this new position and thus strictly to the right. The letter it displaces moves strictly to the left. At a step along axis $i$, the star is either already in the first position or returns there by exchanging places with $B$. After the first step along axis $i$, each move of a copy of $A$ strictly decreases its rank in this order. From that step onward, each copy of $A$ therefore moves at most $d-1$ times.

Since one of the $a$ positions in $I$ is unoccupied by $A$ at the end of the sequence, some copy of $A$ lies outside $I$. This copy must have remained outside $I$ throughout the sequence, since a copy that enters $I$ stays there. It moved at least once in each of the blocks $J_1,\ldots,J_d$. Indeed, at the start of each such block it occupies some position $j\notin I$. It leaves position $j$ no later than the first change of the $A$-endpoint on axis $j$ in that block. The first step along axis $i$ already took place in block $J_0$. Thus the chosen copy of $A$ moved at least $d$ times after that step, contradicting the bound just proved.
\end{proof}

\subsection{Finding a common vertex}\label{sec:common}

Fix $Y\subseteq X$ with $|Y|\ge2$ and put $r=\diam_\infty Y$. Traversing the grids in reverse order, take the first level at which the grid consists of cubes of side length $s>r$. By the choice of $H$, we have $s\le3r$. Thus
\begin{equation}\label{up:scale}
              S=3^Ns\le3^{N+1}r<1/3.
\end{equation}
We can therefore perform another $N$ reverse rounds starting at this level. Throughout these rounds, all side lengths of the cells lie between $s$ and $S$. Since $Y\subset(1/3,2/3)^d$, the cells containing points of $Y$ lie entirely in $(0,1)^d$.

We show that at some stage during these $N$ rounds, for some $a$, all walks from points of $Y$ in $\widehat T_a$ can be extended along their marked edges to a common vertex. To this end, we select a sequence of $d+3$ consecutive blocks. In the first block we determine which endpoints of the coordinate intervals are common to all points of $Y$. We apply Lemma~\ref{lem:words} to the next $d+1$ blocks. The last block allows us to determine the label $D(P)$ of the common vertex~$P$.

We call axis $i$ \emph{stable} over a given sequence of reverse rounds if, for some point $x\in Y$, the same mark is an endpoint of the coordinate interval of $x$ along axis $i$ at the start of the sequence and after every step in it. An axis that is stable over a sequence is stable over every consecutive part of that sequence.

Partition the $N$ rounds into consecutive blocks of $N/(d+3)$ rounds each. If more axes are stable over some block than over the entire sequence, restrict to that block and repeat the partitioning procedure. The number of stable axes increases strictly at each restriction, so there are at most $d$ restrictions. After $q\le d$ restrictions the sequence has length $(d+3)^{d+1-q}$, which is divisible by $d+3$. We thus obtain a sequence for which the set of stable axes is the same over the whole sequence as over each of its $d+3$ blocks. On every other axis, both endpoints of the interval of each point of $Y$ change during every block.

Let $w$ be the side length of the cubes at the start of the selected sequence. On each stable axis, choose a mark that remains an endpoint of the interval of some point $x\in Y$ throughout the sequence. Along this axis, the distance from the chosen mark to the coordinate of any point $y\in Y$ is less than $w+r<2w$. After the first coarsening along this axis, consecutive marks are $3w$ apart. The chosen mark therefore becomes a common endpoint of the intervals of all points of $Y$. It remains a common endpoint for the rest of the sequence, since the mark persists and the grid spacing increases.

On each unstable axis, the intervals of all points of $Y$ coincide by the end of the first block. Indeed, otherwise a grid mark would lie between the coordinates of two points of $Y$ at the end of the block. This mark would have been present in every earlier grid of the block. Its distance from each of the two coordinates is at most $r$, whereas the grid spacing is greater than $r$. The mark would thus have been a common endpoint of the two intervals throughout the first block. The axis would then be stable over this block and hence over the entire sequence. Once the intervals coincide, they continue to coincide under further coarsening.

Consider the grid at the start of the last block. Choose a common vertex $P$ of the cells containing points of $Y$ as follows. On the stable axes take the endpoints that persist as described above, and on the remaining axes take the common $B$-endpoints.

If there is an unstable axis, at least one of the marks defining $P$ disappears during the last block. The first mark to disappear is labeled $B$, since all the chosen marks on stable axes persist. In the forward construction, this mark was the last of the coordinates of $P$ to be introduced. Hence $D(P)=B$.

If all axes are stable and $D(P)=A$, interchange the labels $A$ and $B$. As shown in Section~\ref{sec:construction}, this only renumbers the trees already constructed. Thus in both cases $D(P)=B$.

Let $I$ be the set of indices $i$ for which the mark $P_i$ is labeled $A$, and put $a=|I|<d$. Denote the $d+1$ blocks between the first and last blocks by $J_0,\ldots,J_d$ in the order in which we encounter them during coarsening. We verify the hypotheses of Lemma~\ref{lem:words} for each $x\in Y$.

All axes in $I$ are stable. On each of them, the chosen mark $P_i$ is the $A$-endpoint of the interval of $x$ throughout the blocks $J_0,\ldots,J_d$. On each unstable axis, both endpoints change in every block by the choice of the sequence. Finally, on each stable axis outside $I$, the $B$-endpoint persists, so the $A$-endpoint changes at every coarsening along that axis.

By Lemma~\ref{lem:words}, at the start of the last block the letter $A$ occupies precisely the positions in $I$ in the word of every marked edge in $\widehat T_a$. As shown after Lemma~\ref{lem:vertex}, these edges share a vertex of the tree corresponding to $P$. Extend each walk along its marked edge to this vertex. We will also denote this vertex by~$P$.

\subsection{Path length bounds and Steiner point removal}\label{sec:removal}

\begin{proof}[Completion of the proof of Theorem~\ref{th:up}]
Let $t$ be the side length of the cubes at the start of the last block of the selected sequence. Then $3^{-H}\le t\le S$. For each $x\in Y$, the initial move from $x$ to the midpoint of the chosen edge has length at most $\sqrt d\,3^{-H}$. Each reverse round involves at most $d$ moves, each of length at most the side length of a cube at the end of that round. The side lengths of the cubes at the ends of successive rounds are $3^{1-H},3^{2-H},\ldots,t$. The final move along the marked edge to $P$ has length at most $t$. Thus
\[
 d_{\widehat T_a}(x,P)
 \le \sqrt d\,3^{-H}+dt\sum_{j=0}^{\infty}3^{-j}+t
 \le (\sqrt d+2d+1)S.
\]
For any $x,y\in Y$, it follows that
\[
 d_{\widehat T_a}(x,y)\le d_{\widehat T_a}(x,P)+d_{\widehat T_a}(y,P)\le 2(\sqrt d+2d+1)S.
\]
Combining this with~\eqref{up:scale} gives
\begin{equation}\label{up:aux}
 \diam_{\widehat T_a}Y\le 2(\sqrt d+2d+1)\,3^{N+1}\diam_\infty Y.
\end{equation}

Apply Gupta's theorem~\cite[Theorem~1.1]{gupta} to each tree $\widehat T_j$ with $X$ as the set of terminals. We obtain a tree $T'_j$ with vertex set $X$ such that for all $x,y\in X$,
\[
 d_{\widehat T_j}(x,y)\le d_{T'_j}(x,y)\le8d_{\widehat T_j}(x,y).
\]
The length of each edge $uv$ of $T'_j$ is $d_{T'_j}(u,v)$. Since the edges of $\widehat T_j$ have Euclidean lengths, the triangle inequality gives
\[
 d_{T'_j}(u,v)\ge d_{\widehat T_j}(u,v)\ge \|u-v\|_2.
\]
Replace the length of each edge $uv$ of $T'_j$ by $\|u-v\|_2$ and denote the resulting tree by $T_j$. Then for all $x,y\in X$,
\[
       \|x-y\|_2\le d_{T_j}(x,y)\le d_{T'_j}(x,y)\le 8d_{\widehat T_j}(x,y).
\]
The trees $T_0,\ldots,T_{d-1}$ are chosen independently of~$Y$. For each $Y\subseteq X$ with $|Y|\ge2$, apply the last inequality with $j=a$, where $a$ is the index of the tree for which~\eqref{up:aux} holds. This gives~\eqref{up:diam} with
\[
          C(d)=16(\sqrt d+2d+1)\,3^{N+1},\qquad N=(d+3)^{d+1}.
\]
If $Y$ is a singleton, both sides of~\eqref{up:diam} are zero.
\end{proof}

\section{Strong tree covers of the grid}\label{sec:grid}

Let $F_n=\{1,\ldots,n\}^d$, $\rho(x,y)=\|x-y\|_\infty$, and $U(x)=\{u\in F_n:\rho(u,x)\le1\}$. Following~\cite[Section~5.1]{bkt}, we call a family of trees on $F_n$ with edge lengths given by $\rho$ a \emph{strong tree cover of stretch at most $C$} if for every $x,y\in F_n$ there is a tree $T$ in the family such that
\[
           d_T(u,v)\le C\rho(u,v)
           \qquad\text{for all } u\in U(x),\ v\in U(y).
\]

\begin{cor}\label{cor:grid}
For every positive integer $d$, the least integer $k$ for which there exists a constant $C$ such that every grid $F_n$ admits a strong cover by $k$ trees of stretch at most $C$ is~$d$.
\end{cor}

\begin{proof}
Apply Theorem~\ref{th:up} to $X=F_n$. In each of the resulting trees, replace the length of every edge by the distance between its endpoints in the metric $\rho$. This can only decrease distances in the tree. Given $x,y$, set $Y=U(x)\cup U(y)$ and choose a tree $T$ as in~\eqref{up:diam}. For any $u\in U(x)$ and $v\in U(y)$, we have
\[
 d_T(u,v)\le C(d)\diam_\infty Y
 \le C(d)\bigl(\rho(x,y)+2\bigr)
 \le C(d)\bigl(\rho(u,v)+4\bigr).
\]
If $u\ne v$, then $\rho(u,v)\ge1$, so $d_T(u,v)\le5C(d)\rho(u,v)$. If $u=v$, both sides are zero.

Conversely, suppose that for every $n$ the grid $F_n$ admits a strong cover by $k$ trees with the same stretch bound $C$. Taking $u=x$ and $v=y$ gives~\eqref{cover} on $F_n$. Consider the cube $X=[0,1]^d$ with the metric $\rho$ and its dense subset $S=X\cap\mathbb Q^d$. For any nonempty finite set $F\subset S$, choose a common denominator $q$ for all coordinates of its points. The map
\[
              x\longmapsto qx+(1,\ldots,1)
\]
sends $F$ into $F_{q+1}$ and multiplies all distances by $q$. By the restriction argument in Section~\ref{sec:bounds}, the image of $F$ admits a cover by $k$ trees of stretch at most $8C$. Scaling back by $1/q$ gives such a cover of~$F$. Theorem~\ref{th:low} now gives $k\ge\dim X=d$.
\end{proof}

\begin{remark}
For each $d\ge1$, there is a compact metric space of dimension zero whose finite subsets require exactly $d$ trees for constant stretch. In Euclidean space $\R^d$, let
\[
          K_d=\bigcup_{n=1}^{\infty}2^{-n}\{0,1/n,\ldots,1\}^d.
\]
This set is countable, and its only accumulation point, the origin, belongs to $K_d$. Thus $K_d$ is compact and, by the countable sum theorem, $\dim K_d=0$.

For any finite subset of $[0,1]^d\cap\mathbb Q^d$, let $n$ be a common denominator of its coordinates. Scaling by $2^{-n}$ maps this subset into $K_d$. Since similarities preserve stretch, Theorem~\ref{th:low} applied to the rational points of the cube gives the lower bound. The upper bound follows from Theorem~\ref{th:main}.
\end{remark}

\section*{Disclosure on AI Use}

We used ChatGPT (OpenAI) to help develop the proofs of both bounds and to prepare the manuscript.

\end{document}